\documentclass[manuscript, nonacm]{acmart}

\usepackage{multirow}
\usepackage{subfig}
\usepackage{algorithm}
\usepackage{algorithmic}

\usepackage{booktabs}
\usepackage{tabularx}
\usepackage{array}
\usepackage[table,xcdraw]{xcolor}
\usepackage{placeins}

\usepackage{xcolor}

\usepackage{graphicx}
\usepackage{booktabs}

\usepackage{tikz}

\usepackage{xcolor}
\definecolor{SoftBlue}{RGB}{90,150,255}

\usepackage[dvipsnames]{xcolor}

\usetikzlibrary{
    positioning,
    shapes,
    arrows.meta,
    decorations.pathreplacing
}

\newcolumntype{Y}{>{\raggedright\arraybackslash}X}

\definecolor{tablesection}{gray}{0.92}

\AtBeginDocument{%
  }

\setcopyright{none}

\renewcommand\footnotetextcopyrightpermission[1]{} 
\begin{document}

\title{A Note on Characteristic Time Approximations for LRU Caching with Variable-Size Objects}

\author{Hao Che, Soudabeh Hedayati, XiaoyanShen, Zhijun Wang and Hong Jiang}
\email{hche@cse.uta.edu,sxh1490@mavs.uta.edu,{xiaoyan.shen,zhijun.wang,hong.jiang}@uta.edu}
\affiliation{
  \institution{University of Texas at Arlington}
  \city{Arlington}
  \state{Texas}
  \country{USA}
}

\begin{abstract}
The characteristic-time approximation is widely used to estimate cache hit probabilities for LRU cache models. We revisit a conceptual distinction that becomes essential when cached objects occupy a substantial fraction of the cache capacity $C$. Che et. al. originally introduced an object-specific characteristic time $\tau_n$ for object $n$, defined through the eviction of a designated object following its most recent request. The compact approximation attributed to Che et al., known as Che approximation, by Fricker, et. al. is a further approximation of the original formulation: it replaces object-specific times by a single cache-level characteristic time $T$. This compact occupancy formulation more closely resembles Fagin's earlier cache-wide approximation than the original object-specific construction. Neither Fagin approximation nor Che approximation solves for individual $\tau_n$ values. We restore the original object-level definition and develop an equation-based (EQ) system for variable-size objects under independent reference model (IRM) with general renewal processes. The first-order approximation derived from the governing equations yields $\tau_n\approx T(1-s_n/C)$ for object $n$ of size $s_n$, confirming that the two characteristic times are distinct quantities. We further demonstrate that the approximation admits a mean-field interpretation from the perspective of the mean-field theory in statistical physics, i.e., the inverse of $T$ and $\tau_n$ can be interpreted as the cache-wide mean-field and the force experienced by object $n$ for LRU caches, respectively. 
\end{abstract}
\maketitle
\section{Introduction}
Least-recently-used (LRU) caching remains important for content delivery, web services, edge systems, and AI inference. In general, objects to be cached are different in size, which in many cases spans orders of magnitude with big objects occupying a significant portion of the entire cache, e.g., spanning up to 9 orders \cite{llm-size} and occupying more than 50\% of the cache capacity \cite{aws,llm-wild}.

The increasing presence of objects whose sizes are comparable to cache capacity creates a challenge for conventional characteristic-time estimates. In this regime, object-specific eviction behavior matters: a large object has less residual capacity available to accommodate distinct intervening objects, and hence can be evicted much sooner than a small one. The per-object cache hit ratios based on a cache-wide characteristic time may conceal these differences. 

The characteristic-time approximation that solves for per-object hit ratios was originally given by Che, Wang, and Tung \cite{che-info} and Che, Tung, and Wang \cite{che-jsac}. A key source of ambiguity is the interpretation of characteristic time. In the original work, the starting quantity is the per-object characteristic time $\tau_n$: {\it the eviction time threshold following a request for object $n$ in the absence of another request for object $n$}. 
To simplify analysis of equal-size objects, Che, et. al. \cite{che-info,che-jsac} subsequently approximated $\tau_n$ by a common $T$. Fricker, Robert, and Roberts \cite{robert} discuss a compact cache-occupancy formulation for $T$ under the name ``Che approximation'' and also generalize it to variable object sizes. In this note, we emphasize that the useful mathematical simplification must not be mistaken for the original object-specific formulation, especially when $s_n<<C$ does not hold.

The present note does not dispute the usefulness of the compact occupancy equation for $T$. Instead, it identifies the additional approximation introduced when $T$ is substituted into each object's hit-ratio expression, especially when $s_n/C$ is not small. Our analysis first restores the object-specific definition; then develops the equation system (EQ) for $\tau_n$'s, a generalization of the equation system by Che et. al; and derives its first-order approximation that clearly demonstrates the distinction and interplay between $T$ and $\tau_n$ from the viewpoint of the mean-field theory in statistical physics.

\section{Historical origins and the distinction between characteristic times $\tau_n$ and $T$}
The original papers by Che, et. al. \cite{che-info, che-jsac} developed characteristic-time reasoning in LRU cache model analysis. They introduced an object-specific starting point in terms of $\tau_n$ and subsequent approximated $\tau_n$ $\forall n$ by a common constant $T$ for the case of equal-size objects. Fricker, et al. \cite{robert} presented a compact occupancy equation that solves for $T$, named "Che approximation" and analyzed the accuracy of the approach, thereby popularizing the name ``Che approximation.'' 

Che approximation is a \emph{further approximation of the original Che et al. formulation}, rather than the original object-specific approximation itself. In its cache-wide occupancy equation that solves for $T$, it is structurally closer to an approximation by Fagin \cite{fagin}, an earlier approximation for the average LRU hit ratio under IRM with Bernoulli request arrivals and equal-size objects. Fagin's formulation solves for a cache-level characteristic time $T$, not object-specific $\tau_n$. It turns out that $T$ in Che approximation perfectly aligns with that in Fagin's approximation, rather than $\tau_n$ original defined by Che, et al. and both can be interpreted as, according to Fagin \cite{fagin}: {\it The time window in which there are $C$ distinct requests}. This coincidence results in the subsequent assertion \cite{rediscovery} that Che approximation, credited to Che, et. al. \cite{che-info,che-jsac}, is a rediscovery of Fagin's approximation. This unintentionally conflates the two notions of characteristic time, i.e., object-specific characteristic time $\tau_n$ by Che, et. al. and cache-wide characteristic time $T$ by Fagin. While the conflation appears to be harmless in the case of equal-size objects, it may lead to inaccurate estimation of per-object cache hit ratios in the case of variable-size objects, especially in the regime where $s_n<<C$ does not hold.  

Specifically, for $N$ unit-size objects and independent Poisson arrival rates $\lambda_i$, for $i=1,...,N$, according to Che, et. al. \cite{che-info,che-jsac}, the object-specific balance has the form
\begin{equation}\sum_{i=1,i\ne n}^N[1-e^{-\lambda_i\tau_n}]= C, ~~~~~~~for~~n=1,...,N.\label{eq:original}\end{equation}
The exclusion of $n$ is essential: requests for $n$ refresh its LRU position rather than contribute to eviction. With $\tau_n$ obtained by solving Eq. (\ref{eq:original}), per-object hit ratios are then given as follows,
\begin{equation}
\label{che-h}
h(n)= 1-e^{-\lambda_n\tau_n}, ~~~~~~~for ~~~ n=1,2,...,N
\end{equation}
In deriving the per-object hit ratios for a two-tier hierarchical LRU caching system, Che, et. al. further assume that $\tau_n\approx T$, $\forall n$. 

By including the omitted term in Eq. (\ref{eq:original}), Fricker et. al. \cite{robert} give an explicit compact occupancy equation for $T$ as follows,
\begin{equation}\sum_{i=1}^{N}[1-e^{-\lambda_iT}]=C,\label{eq:common}\end{equation}
which is credited to Che, et. al. and called Che approximation.
It turns out that this approximation perfectly aligns with Fagin's definition of $T$, which is given by, 
\begin{equation}
\label{fagin-T}
    \sum_{i=1}^{N} \left(1 - (1-p_i)^T\right) = C,
\end{equation}
a discrete-time version of the LRU cache under IRM with $p_i$ being the probability that object $i$ is requested at any given discrete time. 

Furthermore, for variable-size objects, Fricker, et. al. give the following compact occupancy equation,
\begin{equation}\sum_{i=1}^{N}s_i[1-e^{-\lambda_iT}]=C.\label{eq:occupancy}\end{equation}
Again, it perfectly aligns with a generalized version of Fagin's definition of $T$: {\it the time window in which the total amount of the data attributed by distinct objects is $C$}. Accordingly, for the discrete-time version, $T$ is given by, 
\begin{equation}
\label{fagin-T}
    \sum_{i=1}^{N} s_n\left(1 - (1-p_i)^T\right) = C.
\end{equation}

As a cache-wide characteristic time, in principle, $T$ should be used to estimate the overall cache hit/miss ratio only, which is the case in Fagin's work. 
However, Fricker et. al. proposed to use it for the estimation of per-object hit ratios by replacing $\tau_n$ with $T$ in Eq. (\ref{che-h}), i.e., $h(n)=1-e^{-\lambda_nT}$, for $n=1,2,...,n$. This limits the applicability of $h(n)$ to the regime where $s_n<<C$ or $\tau_n\approx T$, $\forall n$, as the authors acknowledged. This formulation further unintentionally conflates the two notions of characteristic time. 

\section{Equation-based approximation and mean-field interpretation}
\subsection{Restoring the object-specific eviction balance}
For variable-size objects in regimes where $s_n<<C$ may not hold, returning to the original eviction definition by Che, et. al. suggests the deterministic occupancy approximation
\begin{equation}\sum_{i=1,i\ne n}^Ns_i[1-e^{-\lambda_i\tau_n}]= C-s_n,~~~~~~~~ for~~n=1,2,...,N,\label{eq:eq}\end{equation}
because a cached object of size $s_n$ needs only approximately $C-s_n$ additional occupied capacity to be evicted. 
The left-hand side is the expected total size of distinct other objects requested over the interval $\tau_n$ and the right-hand side is the residual capacity while $n$ remains resident. This is an approximation to an eviction time threshold, not an exact sample-path identity: real LRU eviction depends on discrete object sizes, ordering, and fluctuations. 

Furthermore, we note that Eq. (\ref{eq:eq}) only works for Poisson request arrival processes, where the memoryless property of the request interarrival times allows the CDFs to be used directly in the summation on the left-hand side.  For the general renewal request arrival processes, one must use the following more general equations for $\tau_n$'s,
\begin{equation}
\label{che-Tn-size-general}
    \sum_{i=1, i\neq n}^{N} s_i \lambda_i \int_{0}^{\tau_n} (1 - F_i(\tau)) d\tau= C-s_n, ~~~~~~~for~~n=1,2,...,N.
\end{equation}
where $F_i(\tau)=P_i(t<\tau)$ is the CDF of the next request arrival time for object $i$. The integral multiplied by $\lambda_i$ is the CDF of the forward recurrence (residual waiting) time. 

With $\tau_n$'s calculated from Eq. (\ref{che-Tn-size-general}), per-object hit ratios for an LRU cache with variable-size objects can then be estimated as follows:
\begin{equation}
\label{che-Tn-size-general-h}
    h(n)= \lambda_n \int_{0}^{\tau_n} (1 - F_n(\tau)) d\tau, ~~~~~~~for~~n=1,2,...,N.
\end{equation}
For the case of Poisson arrivals, Eq. (\ref{che-Tn-size-general-h}) degenerates to Eq. (\ref{che-h}). We call this approximation EQuation-based approximation (EQ). 

Accordingly, $T$ satisfies the following equation, 
\begin{equation}
\label{che-T-size-general}
    \sum_{i=1}^{N} s_i \lambda_i \int_{0}^{T} (1 - F_i(\tau)) d\tau= C, ~~~~~~~for~~n=1,2,...,N.
\end{equation}
which degenerates to Eq. (\ref{eq:occupancy}) for the case where the arrival processes are Poisson.

\subsection{First-Order Approximation of EQ}
Perform the Taylor expansion around zero for the integral,
\begin{equation}
\int_0^{\tau_n}[1-F_i(\tau)]\,d\tau
=\tau_n-\frac{F'_i(0)}{2}\tau_n^2+o(\tau_n^2);
\end{equation}
 take the first-order approximation by only keeping the first term, $\tau_n$; and substitute it into Eqs. (\ref{che-Tn-size-general}) and (\ref{che-T-size-general}), we have, 
\begin{equation}
\label{eq:T-tau}
\tau_n\sum_{i=1,i\ne n}s_i\lambda_i\approx C-s_n, ~~~~and~~~~~ T\sum_{i=1}^{N}s_i\lambda_i\approx C.
\end{equation}
Further assuming that $s_n\lambda_n\ll\sum_{i=1}^N s_i\lambda_i$, or equivalently, $\sum_{i=1,i\ne n}^N s_i\lambda_i\approx\sum_{i=1}^N s_i\lambda_i$, Eq. (\ref{eq:T-tau}) yields,
\begin{equation}
\label{eq:first-order}
\boxed{\tau_n\approx T\left(1-\frac{s_n}{C}\right),}
\end{equation}
the first-order approximation of EQ. 

The first-order approximation confirms that $T$ and $\tau_n$ are indeed distinct quantities, although they become approximately equal when $s_n<<C$. In what follows, we take a deeper dive into the interpretation of the physical means of these two quantities from the viewpoint of the mean-field theory in statistical physics.

\subsection{The First-Order Approximation Admits Mean-Field Interpretation}
In a many-particle system in statistical physics, such as a many-electron system, the mean-field description replaces the detailed interactions among individual particles with a common effective field, known as the mean field. For example, electron $n$ with charge $q_n$ interacts with a mean electric field $\mathbf{E}$, rather than with all other electrons individually, and experiences a force $\mathbf{F}_n\approx q_n\mathbf{E}$. 

Now, by recasting Eq. (\ref{eq:first-order}) as, 
\begin{equation}
\frac{1}{\tau_n}\hat{\mathbf r}=\frac{1}{1-s_n/C}\frac{1}{T}\hat{\mathbf r},
\end{equation}
where $\hat{\mathbf r}$ is a unit vector pointing toward the bottom of the LRU cache, and with analogy to the mean-field theory in statistical physics, we identify the mean-field $\bf E$, charge $q_n$, and force $\bf F_n$ for LRU caches as follows:
\begin{equation}
\mathbf{E}=\frac{1}{T}\hat{\mathbf r},\qquad
q_n=\frac{1}{1-s_n/C},\qquad
\mathbf{F}_n=\frac{1}{\tau_n}\hat{\mathbf r},
\end{equation}
Indeed, $\bf{E}$, as defined above, is a cache-wide quantity common to all objects and therefore plays the role of a mean field in the LRU cache system. Its magnitude increases as $T$ decreases, reflecting the increasing intensity of interactions among cached objects. Meanwhile, the effective force $\bf{F}_n$ captures the object-specific response to this common field through the interaction between the effective charge $q_n$ and the common field $\bf E$. In particular, as $s_n/C \to 1$, the effective charge $q_n \to \infty$, and consequently, the magnitude of $\bf{F}_n$ increases without bound, corresponding to $\tau_n \to 0$. Conversely, as $s_n/C \to 0$, we have $q_n \to 1$, so that $\bf{F}_n$ approaches $\mathbf{E}$, corresponding to $\tau_n \to T$. These limiting behaviors, as predicted by the first-order approximation, are consistent with the relationship between force, charge, and mean field in a many-particle system. Thus, the inverse characteristic times $1/T$ and $1/\tau_n$ admit a natural mean-field interpretation as the cache-wide effective field and the effective force experienced by object $n$, respectively.

The above analogy is interpretive: it is not an independent derivation and no mean-field limit theorem is claimed. The final result \emph{admits a mean-field interpretation} because it follows from the equation-based reduction.

\section{Conclusions}
Returning to the original object-specific eviction definition separates the $N$ object-level characteristic times from the single cache-level time of the compact occupancy approximation. The latter was credited to Che et al. by Fricker et al., but is a further approximation of Che et al.'s original formulation and is structurally closer to Fagin's cache-wide approximation. The EQ system restores the per-object balances; its first-order approximation gives $\tau_n\approx T(1-s_n/C)$ and \emph{admits a mean-field interpretation}, where $T$ and $\tau_n$ can be interpreted as corresponding to the cache-wide mean-field and the force experienced by object $n$, respectively.

\bibliographystyle{acm}
\bibliography{reference-cache}
\end{document}